\documentclass[conference]{IEEEtran}

\IEEEoverridecommandlockouts

\usepackage[utf8]{inputenc}
\usepackage[T1]{fontenc}
\usepackage{graphicx}
\usepackage{amsmath}
\usepackage{booktabs}
\usepackage[group-minimum-digits=4,per-mode=fraction]{siunitx}
\usepackage[caption=false,font=footnotesize]{subfig}
\usepackage[noadjust]{cite}
\usepackage{url}

\graphicspath{{figures/}}
\DeclareGraphicsExtensions{.pdf,.png,.jpg,.jpeg}

\begin{document}

\title{Second-Life Batteries in Stationary Applications and Performance Drift Quantification}

\author{\IEEEauthorblockN{Chunyang Zhao\IEEEauthorrefmark{1},
Nathalie Hagenauer\IEEEauthorrefmark{1},
Magnus Fich Rabjerg\IEEEauthorrefmark{1},
Daniel-Ioan Stroe\IEEEauthorrefmark{2},
Torben Damgaard\IEEEauthorrefmark{3},
\\
and
Chresten Tr{\ae}holt\IEEEauthorrefmark{1}}
\IEEEauthorblockA{\IEEEauthorrefmark{1}Department of Wind and Energy Systems, Technical University of Denmark, Kongens Lyngby, Denmark\\
Email: chuzh@dtu.dk, s233674@student.dtu.dk, magrab@dtu.dk, ctra@dtu.dk}
\IEEEauthorblockA{\IEEEauthorrefmark{2}AAU Energy, Aalborg University, Aalborg, Denmark\\
Email: dis@energy.aau.dk}
\IEEEauthorblockA{\IEEEauthorrefmark{3}NT Energy ApS, R{\o}dding, Denmark\\
Email: td@ntenergy.dk}
}

\maketitle

\begin{abstract}
This paper investigates five heterogeneous second-life lithium-ion cells operated in a series string for stationary energy-storage applications. A controlled 1C cycling experiment without active balancing was conducted over more than 1000 cycles. Performance drift was quantified by extracting the charging capacity captured while each cell traversed the fixed 3.5--4.1~V range. Between cycles 1--50 and 950--1000, mean captured capacity decreased by 13.1--18.4\%, with imbalance behavior between the cells, with Cell~1 exhibiting the largest decline. A forecasting framework using the cycle index and the 10 most recent capacities was evaluated with chronological train--test splitting. Ridge regression predicted next-50 mean capacity with a 0.4005~Ah mean absolute error (MAE) and $R^2=0.7648$, whereas next-50 slope prediction was weak. Regime-specific analysis, therefore, considered the next 50 net capacity changes before and after cycle 600. The results demonstrate useful long-horizon capacity forecasting and show that later battery behavior is complex but has good potential for second-life usage.
\end{abstract}


\section{Introduction}
The rapid growth of electric-vehicle deployment over the last two decades is creating an increasing number of lithium-ion batteries that no longer satisfy automotive performance requirements but may retain sufficient capacity for less demanding stationary applications \cite{harper2019recycling}. Although recycling remains essential at final end of life, repurposing suitable retired batteries can recover additional service value before material recycling \cite{cui2024secondlife}. Repurposing can also reduce demand for newly manufactured cells and support renewable-energy integration, peak shaving, backup power, and local energy management \cite{zhao2023bessreview}. However, its technical and economic feasibility remains uncertain because retired batteries typically differ in capacity, internal resistance, degradation behavior, and remaining useful life \cite{zhu2021secondlife}.

Cell heterogeneity becomes particularly important when second-life cells are repurposed in series-connected systems to achieve a higher voltage. Although the same current passes through all cells, differences in capacity and impedance cause their states of charge and terminal voltages to evolve unevenly \cite{hu2022secondlife}. Consequently, the weakest or most degraded cell may reach its upper or lower voltage limit before the remaining cells, forcing the battery-management system to terminate charging or discharging and thereby reducing the usable capacity of the entire string \cite{stroe2017pfr}. These differences may become progressively more pronounced during long-term operation, especially when active balancing is unavailable or intentionally omitted. Quantifying this performance drift is therefore essential for evaluating whether heterogeneous second-life cells can be safely and effectively reconfigured for stationary use \cite{martinezlaserna2018technical}.

Previous studies have investigated lithium-ion battery aging, state estimation, and balancing methods, while second-life research has often focused on cell sorting, economic assessment, or individual-cell characterization \cite{li2023secondlife}. Comparatively limited experimental evidence is available on how heterogeneous second-life cells evolve when operated in series over several hundred cycles. In particular, the relationship between cell-level voltage divergence, capacity evolution, string-level operational limits, and short-term degradation forecasting has not been sufficiently quantified under controlled operation without active balancing \cite{jo2022ahthroughput}. Addressing this gap requires both long-duration experimental measurements and forecasting methods that can extract useful degradation information from recent operational data. Measurements from a series-connected second-life battery can establish an experimental performance baseline and inform future system configuration and balancing strategies \cite{haram2023secondlife, zhao2023batteryhealth}.

\begin{figure}[!t]
    \centering
    \includegraphics[width=0.90\linewidth]{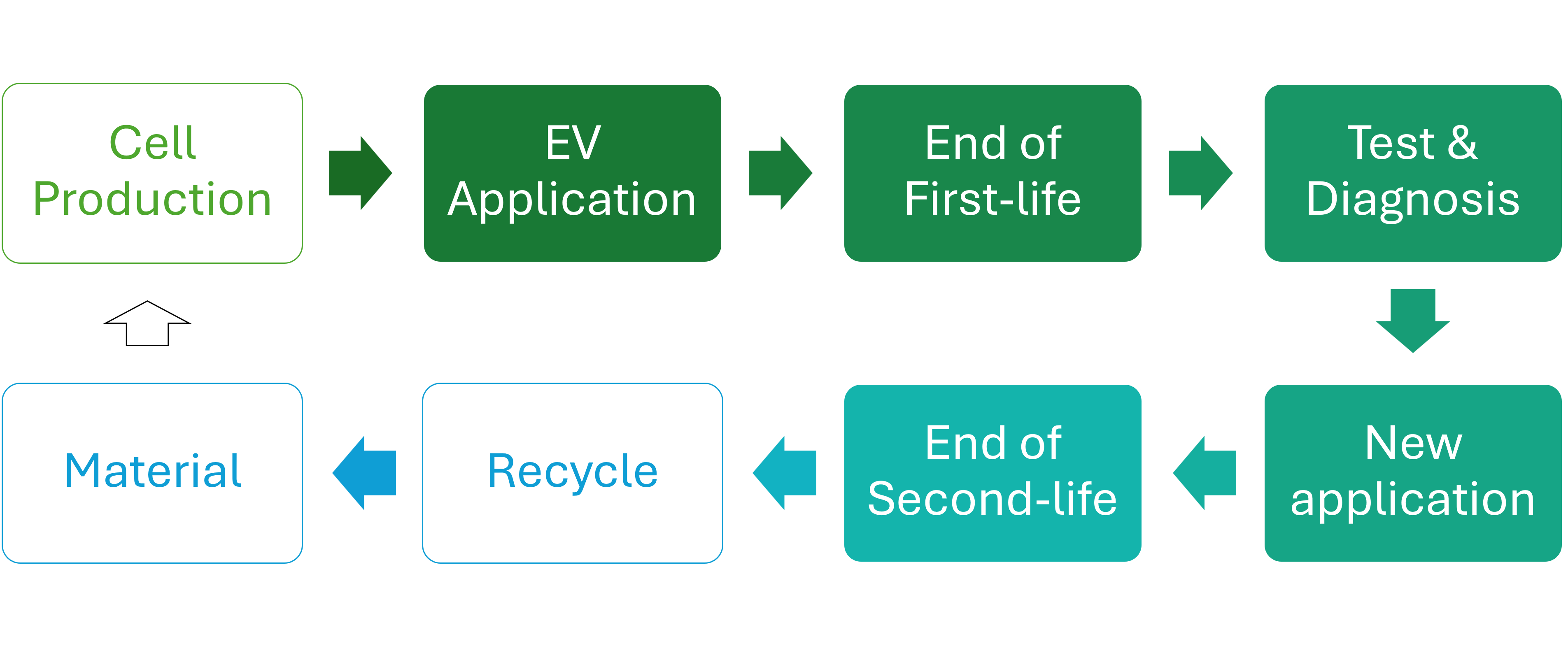}
    \caption{Lifecycle flow from first-life electric vehicle use to second-life application and recycling.}
    \label{fig:process_flow}
\end{figure}

Figure~\ref{fig:process_flow} summarizes the battery-cell lifecycle from production and first-life electric-vehicle use through diagnosis, stationary second-life service, and recycling \cite{braco2020experimental}. This work focuses on the interval from retirement from the vehicle through second-life operation, highlighted in dark color.
We investigate heterogeneous second-life lithium-ion cells recovered from electric-vehicle modules and reconfigured into a series-connected stationary battery setup. The cells are cycled at 1C without active balancing, while individual voltage and temperature measurements are recorded to quantify long-term performance divergence.
Furthermore, this paper experimentally quantifies drift propagation in heterogeneous second-life cells and evaluates data-driven forecasting of capacity evolution. The main contributions are:

\begin{itemize}
    \item Reconfiguration of retired electric-vehicle cells into a series-connected stationary battery setup;
    \item A controlled long-duration series-cycling dataset without active balancing for more than 1000 cycles;
    \item Performance-drift quantification using capacity extracted over a fixed 3.5--4.1~V cell-voltage range and compared across lifetime windows;
    \item A forecasting framework for next-horizon capacity and degradation-rate prediction.
\end{itemize}
The results establish an experimental baseline for evaluating the performance of heterogeneous second-life cells for potential stationary applications and demonstrate how data-driven models can use recent cycling measurements to forecast capacity evolution and degradation.

\section{Methodology}
\begin{figure}[!t]
    \centering
    \subfloat[Hardware connection picture]{%
        \includegraphics[width=0.75\linewidth]{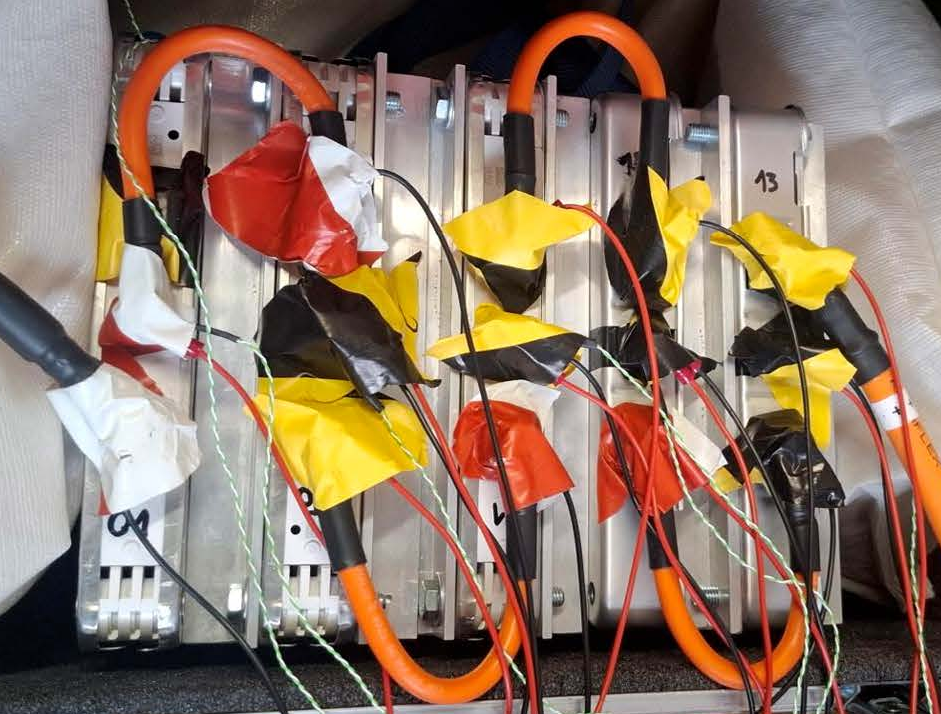}
        \label{fig:hardware_photo}}
    
    \vspace{0.1mm}
    
    \subfloat[Hardware connection schematic]{%
        \includegraphics[width=0.85\linewidth]{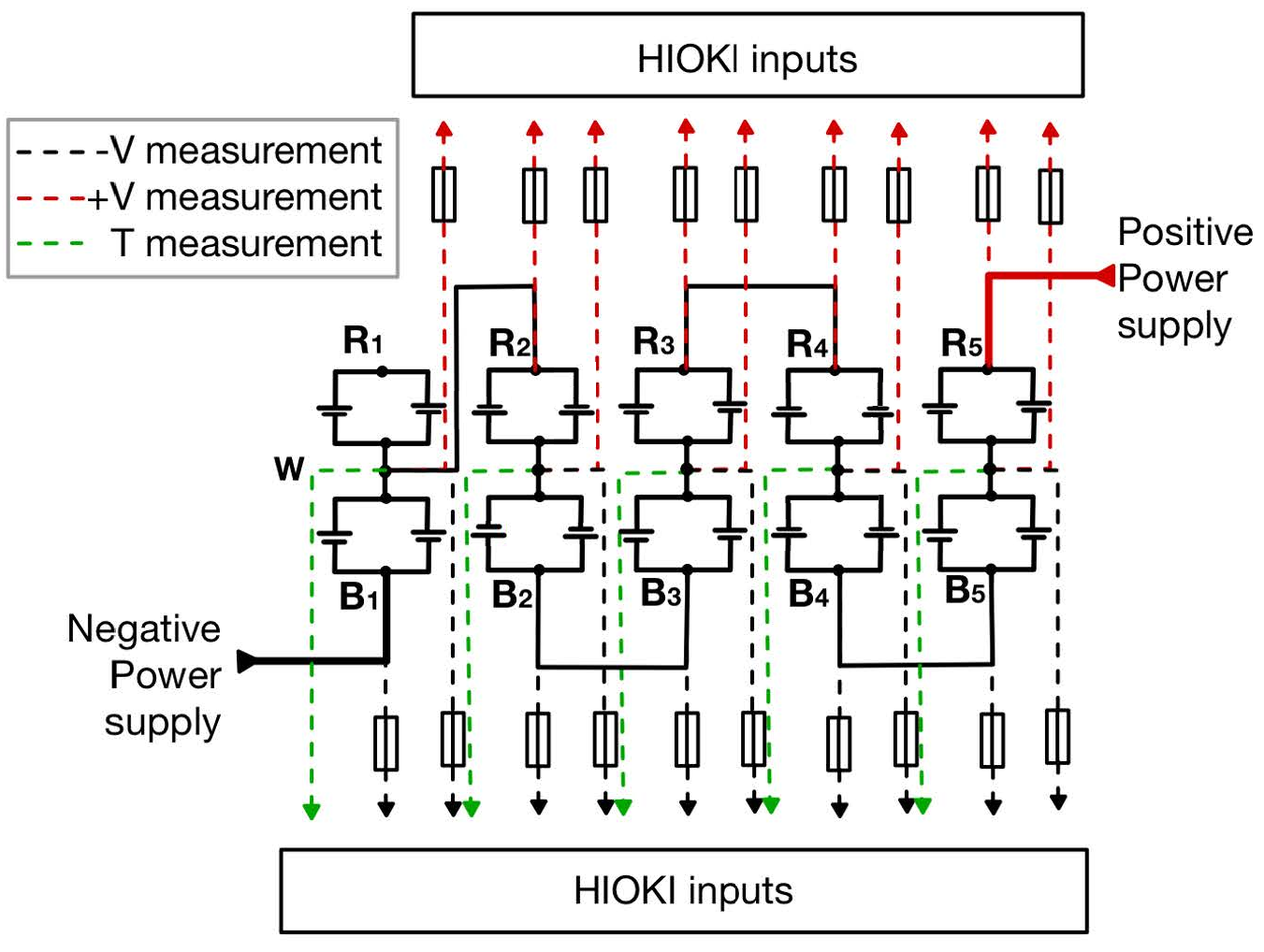}
        \label{fig:hardware_schematic}}
    
    \caption{Experimental hardware setup for series-connected second-life battery testing.}
    \label{fig:hardware_setup}
\end{figure}

Second-life LMO cells recovered from Nissan Leaf modules were reconfigured for controlled laboratory testing. Before the series operation, the cells were charged to similar voltage levels and connected in parallel for passive equalization. They were subsequently reconfigured into a series string and cycled continuously at 1C, corresponding to \SI{66.2}{A}, using programmable DC equipment and an emergency disconnection system, as shown in Fig. \ref{fig:hardware_setup}. 
Charge and discharge transitions were triggered when any individual cell reached the voltage limits of \SI{4.2}{V} on charge or \SI{2.5}{V} on discharge. No active balancing was used during cycling. Cell voltages and temperatures were logged at \SI{1}{Hz} using a HIOKI LR8400-20 data logger.

\begin{figure}[tb]
    \centering
    \subfloat[Raw voltage behavior over selected cycles]{%
        \includegraphics[width=\columnwidth]{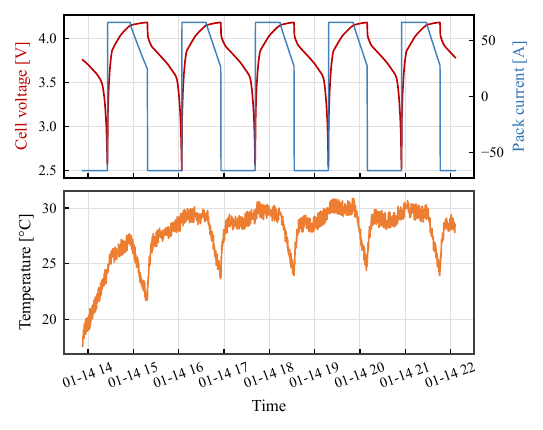}
        \label{fig:testing_example}}
    
    \vspace{0.1mm}
    
    \subfloat[Unfiltered full-range discharging-capacity evolution for Cell 1]{%
        \includegraphics[width=\columnwidth]{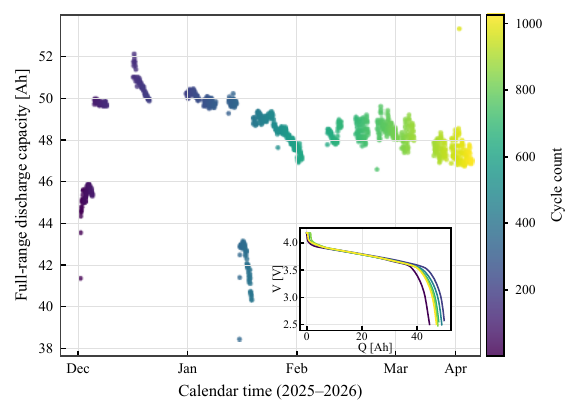}
        \label{fig:cell1_capacity_time}}
        
    \caption{Representative cycling behavior and full-range discharge-capacity drift.}
    \label{fig:testing_and_drift}
\end{figure}

The experimental architecture included redundant safety layers, real-time cell-level voltage and temperature monitoring, and automated circuit interruption through the emergency management system. The test platform therefore enabled long-term operation under defined safety constraints while exposing the effects of cell mismatch under the imposed operating conditions. Figure~\ref{fig:testing_and_drift} presents representative cycle-level operation and the full-range discharging-capacity record for Cell~1. The raw discharge-capacity estimates fluctuate during testing, while the inset capacity--voltage curves show an overall reduction in delivered capacity for later cycles. Because this variation can obscure gradual decline, the common charging-voltage window is used below for consistent cycle-to-cycle and cell-to-cell comparison.

\subsection{Data Processing}
For each detected charging cycle, performance drift was quantified from the capacity captured while the cell voltage increased through the common 3.5--4.1~V window. Fixing the voltage range isolates changes in the charge required to traverse the same electrochemical operating interval and permits a like-for-like comparison across cells and cycles despite differences in their full-cycle voltage trajectories. Cycles affected by transient or oscillatory behavior were screened using a 2\% turbulence criterion; no values were imputed for unavailable logger intervals. The retained capacity of each cell was normalized by the mean of its first 50 retained cycles for comparison of degradation trajectories. The resulting cycle-capacity series was used for lifetime-window statistics and chronological battery-degradation forecasting.

\begin{figure*}[!t]
    \centering
    \includegraphics[width=0.96\textwidth]{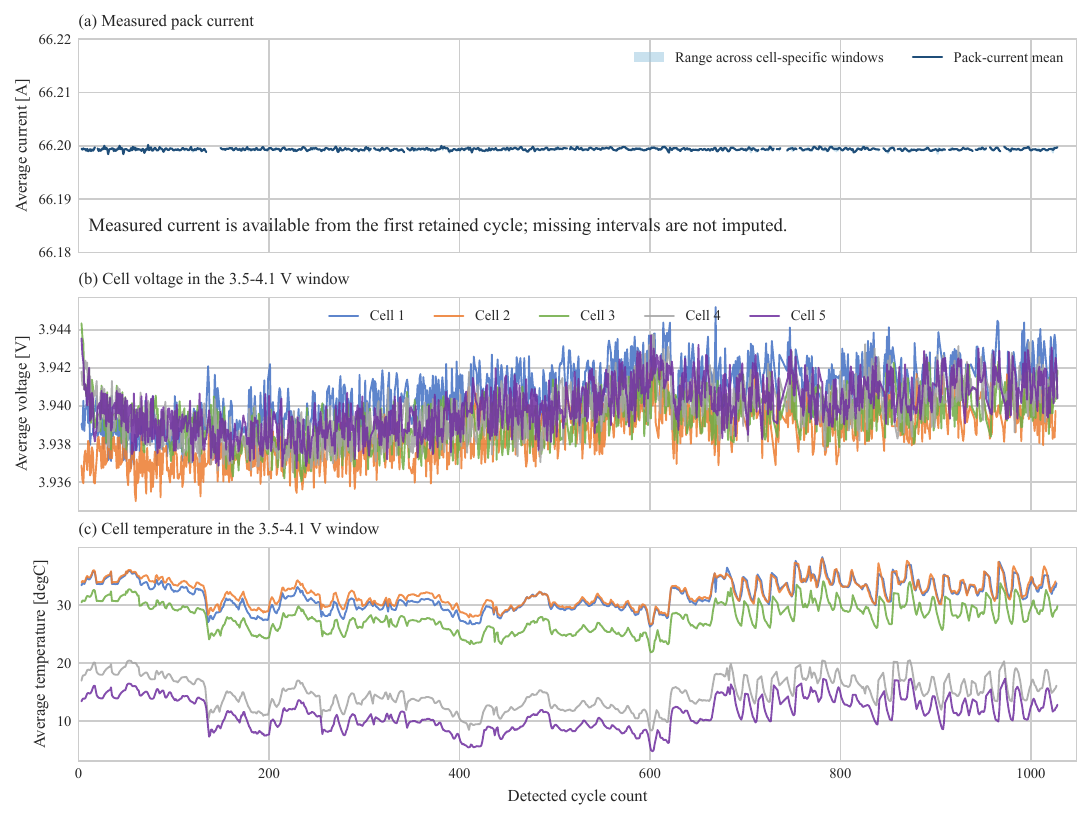}
    \caption{Per-cycle mean measured pack current, mean cell voltage, and mean temperature within the retained 3.5--4.1~V charging window.}
    \label{fig:cycle_average_signals}
\end{figure*}

\begin{figure}[!t]
    \centering
    \includegraphics[width=\columnwidth]{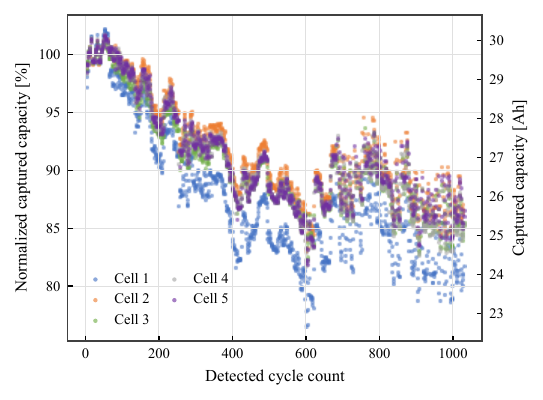}
    \caption{Normalized captured-capacity evolution across the tested cells with first-50-cycle baseline (29.63 Ah).}
    \label{fig:degradation_overview}
\end{figure}

Figure~\ref{fig:cycle_average_signals} summarizes the corresponding per-cycle mean pack current, cell voltage, and cell temperature. Figure~\ref{fig:degradation_overview} shows the normalized capacity evolution; its right-hand scale provides an Ah reference based on the pooled first-50-cycle baseline.
Table~\ref{tab:capacity_window_summary} quantifies the captured charging capacity over selected lifetime intervals. The averages are calculated using all retained cycles available in each interval, and each percentage change is referenced to the corresponding cell's average over cycles 1--50. By cycles 950--1000, the captured capacity had decreased by 13.1--18.4\% across the five cells. Cell~1 exhibited the largest relative decline, whereas Cell~2 showed the smallest reduction, demonstrating persistent differences in the degradation behavior of cells operated under the same series current.
The averages use all retained cycles available in each interval, and each percentage change is referenced to the corresponding cell's cycles 1--50 average. The partial recovery around cycles 750--800 occurs across the cells and is retained as an observed dataset feature rather than being forced into a monotonic degradation trajectory.

\begin{table}[!t]
\centering
\caption{Filtered Charging-Capacity Evolution Over the Full Dataset}
\label{tab:capacity_window_summary}
\begin{tabular}{lrrrrr}
\toprule
Metric & Cell 1 & Cell 2 & Cell 3 & Cell 4 & Cell 5 \\
\midrule
Avg. 1--50 (Ah)       & 28.92 & 30.69 & 29.47 & 29.75 & 29.22 \\
Avg. 250--300 (Ah)    & 25.80 & 28.66 & 27.09 & 27.56 & 27.04 \\
Change 250--300 (\%)  & -10.8 & -6.6  & -8.1  & -7.3  & -7.4  \\
Avg. 500--550 (Ah)    & 24.31 & 27.37 & 25.96 & 26.24 & 25.74 \\
Change 500--550 (\%)  & -16.0 & -10.8 & -11.9 & -11.8 & -11.9 \\
Avg. 750--800 (Ah)    & 25.22 & 28.16 & 26.66 & 26.90 & 26.54 \\
Change 750--800 (\%)  & -12.8 & -8.2  & -9.5  & -9.6  & -9.2  \\
Avg. 950--1000 (Ah)   & 23.60 & 26.66 & 25.18 & 25.42 & 25.26 \\
Change 950--1000 (\%) & -18.4 & -13.1 & -14.5 & -14.5 & -13.5 \\
\bottomrule
\end{tabular}
\end{table}

\section{Modeling and Results}
\label{sec:modeling_results}

\subsection{Modeling Setup}

The retained captured-capacity trajectories from all five cells were used to develop data-driven forecasting models. Within each cell, samples were ordered chronologically and divided into 80\% training data and 20\% held-out test data. Consequently, all test samples occurred later in time than the corresponding training samples, providing an evaluation of forecasting performance during later operation. Temperature was not included as an input feature in the present analysis.

For each prediction sample, the input vector contained the cycle index and the 10 most recent captured-capacity values,
\[
\{Q_k,Q_{k-1},\ldots,Q_{k-9}\}.
\]
The models predicted statistics calculated over the following $H$ cycles. For the primary prediction horizon of $H=50$, two targets were defined as
\begin{align}
\text{(T1) } \bar{Q}_{k+1:k+50}
&=
\frac{1}{50}\sum_{i=1}^{50}Q_{k+i},
\\
\text{(T2) } r_{k+1:k+50}
&=
\operatorname{slope}
\left(
Q_{k+1},Q_{k+2},\ldots,Q_{k+50}
\right),
\end{align}
where T1 denotes the mean captured capacity over the following 50 cycles and T2 denotes the least-squares linear capacity slope over the same interval, expressed in Ah/cycle.

Five regression algorithms were evaluated using the same input features and chronological data split: linear regression, ridge regression, gradient boosting, random forest, and extra trees. For the next-50-cycle evaluation, the combined dataset contained 3498 training samples and 877 held-out test samples.

\subsection{Next-50-Cycle Prediction}

Table~\ref{tab:t1_next50} compares the performance of the five models for predicting the next-50-cycle mean capacity. Ridge regression achieved the lowest test error, with an MAE of 0.4005~Ah and an $R^2$ of 0.7648. Linear regression produced nearly identical results, whereas the three tree-based ensemble models showed higher errors and lower $R^2$ values. These results indicate that the long-horizon mean-capacity trajectory is predominantly smooth and can be represented effectively by a regularized linear relationship based on recent capacity history.

\begin{table}[!t]
\centering
\caption{Next-50-Cycle Mean-Capacity Prediction}
\label{tab:t1_next50}
\begin{tabular}{lrrrr}
\toprule
Model & MAE (Ah) & RMSE (Ah) & MAPE (\%) & $R^2$ \\
\midrule
Ridge regression   & 0.4005 & 0.4968 & 1.5682 & 0.7648 \\
Linear regression  & 0.4014 & 0.4976 & 1.5712 & 0.7640 \\
Gradient boosting  & 0.5587 & 0.6590 & 2.1901 & 0.5861 \\
Extra trees        & 0.5703 & 0.6755 & 2.2509 & 0.5651 \\
Random forest      & 0.6037 & 0.7117 & 2.3825 & 0.5173 \\
\bottomrule
\end{tabular}
\end{table}

Table~\ref{tab:t2_next50} presents the corresponding results for the next-50-cycle capacity-slope target. Gradient boosting achieved the lowest MAE and RMSE, with values of 0.01057 and 0.01270~Ah/cycle, respectively. However, its $R^2$ was only 0.0281, indicating that the model explained very little of the variation among the individual future slope values. The remaining models produced negative $R^2$ values, meaning that their predictions were less accurate than using the mean test-set slope as a constant baseline.

\begin{table}[!t]
\centering
\caption{Next-50-Cycle Capacity-Slope Prediction}
\label{tab:t2_next50}
\begin{tabular}{lrrr}
\toprule
Model & MAE & RMSE & $R^2$ \\
 & \multicolumn{2}{c}{(Ah/cycle)} & \\
\midrule
Gradient boosting  & 0.01057 & 0.01270 &  0.0281 \\
Random forest      & 0.01147 & 0.01327 & -0.0604 \\
Extra trees        & 0.01202 & 0.01533 & -0.4149 \\
Ridge regression   & 0.01714 & 0.02017 & -1.4503 \\
Linear regression  & 0.01716 & 0.02019 & -1.4548 \\
\bottomrule
\end{tabular}
\end{table}

The comparison between Tables~\ref{tab:t1_next50} and
\ref{tab:t2_next50} reveals two different levels of predictability. The mean capacity over the following 50 cycles can be forecast with comparatively high accuracy, whereas the local capacity slope remains difficult to predict because it is more sensitive to short-term fluctuations, test interruptions, and temporary recovery effects. Although gradient boosting estimates the typical magnitude of the future slope more accurately than the other models, its near-zero $R^2$ shows that it does not reliably track the variation between individual prediction windows.

Mean absolute percentage error is not reported for T2 because the true slope values frequently approach or cross zero. Under these conditions, percentage-based errors become singular or disproportionately large and are therefore not meaningful indicators of prediction performance.

\begin{figure*}[!t]
    \centering
    \includegraphics[width=0.98\textwidth]{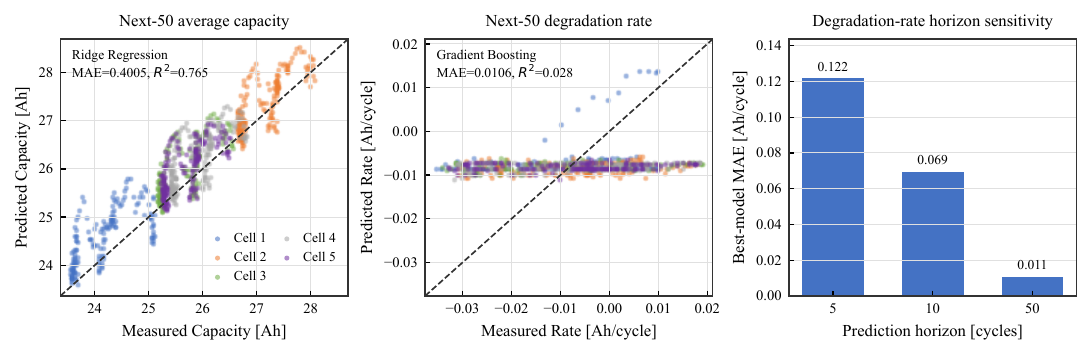}
    \caption{Modeling results. Left: measured and predicted
    next-50-cycle mean capacity using ridge regression. Center: measured
    and predicted next-50-cycle capacity slope using gradient boosting.
    The dashed lines indicate ideal predictions. Right: lowest
    capacity-slope MAE obtained at each tested prediction horizon.}
    \label{fig:modeling_results_overview}
\end{figure*}

Figure~\ref{fig:modeling_results_overview} provides a graphical comparison of the held-out prediction results. The left panel shows that ridge-regression predictions of next-50-cycle mean capacity remain relatively close to the ideal prediction line. In contrast, the center panel shows considerably greater dispersion in the gradient-boosting capacity-slope predictions. The right panel compares the lowest capacity-slope MAE obtained at each tested prediction horizon.

\subsection{Horizon Sensitivity}

\begin{table}[!t]
\centering
\caption{Best Capacity-Slope Model at Each Prediction Horizon}
\label{tab:horizon_compare}
\begin{tabular}{llrr}
\toprule
Horizon & Best model & MAE (Ah/cycle) & $R^2$ \\
\midrule
Next 5 cycles  & Linear regression & 0.12174 & 0.2820 \\
Next 10 cycles & Linear regression & 0.06933 & 0.2525 \\
Next 50 cycles & Gradient boosting & 0.01057 & 0.0281 \\
\bottomrule
\end{tabular}
\end{table}

To evaluate the influence of prediction-window length, the capacity-slope target was additionally calculated over horizons of 5, 10, and 50 cycles. Table~\ref{tab:horizon_compare} reports the best-performing model at each horizon. Linear regression achieved the highest $R^2$ for the next-5- and next-10-cycle targets, whereas gradient boosting produced the lowest MAE for the next-50-cycle target.
As shown in Table~\ref{tab:horizon_compare}, the absolute slope error decreased substantially as the prediction horizon increased. This reduction occurs because longer windows average out short-term capacity fluctuations and produce slopes with smaller magnitudes and lower variance. However, the corresponding $R^2$ also decreased and approached zero for the 50-cycle horizon. The lower next-50-cycle MAE should therefore not be interpreted as improved tracking of local degradation dynamics.

The next-50-cycle slope is more appropriately interpreted as a smoothed long-term trend indicator than as an accurate prediction of cycle-specific degradation behavior. By comparison, the next-50-cycle mean-capacity target provides a more reliable and practically interpretable forecast. Overall, the results support linear regularization for long-horizon mean-capacity prediction, while nonlinear gradient boosting provides a lower absolute error for the noisier capacity-slope target without explaining much of its window-to-window variation.

\subsection{Regime-Specific Prediction Before and After Cycle 600}

The weak T2 results indicate that a fitted local capacity slope is highly sensitive to the non-monotonic behavior of the captured-capacity trajectories. A more operationally interpretable target is therefore defined as the difference between the current capacity and the mean capacity expected over the following 50 cycles:
\begin{equation}
\text{(T3) }\Delta\bar{Q}_{k+1:k+50}
=
\bar{Q}_{k+1:k+50}-Q_k.
\end{equation}
A negative T3 value indicates that the mean capacity over the following 50 cycles is expected to be lower than the current capacity, whereas a positive value indicates a temporary increase or recovery. Unlike the local-slope target, T3 directly quantifies the expected change in delivered capacity over the prediction horizon and remains interpretable when the trajectory contains interruptions or recovery steps.

To investigate whether a single stationary input--output relationship adequately represents the complete experiment, the samples were divided at cycle 600. For the early regime, the entire 50-cycle target window was required to end no later than cycle 600. For the late regime, all 10 historical input cycles were required to occur after cycle 600. Samples whose input or target windows crossed the regime boundary were excluded. The same five regression algorithms and chronological 80/20 train--test split were then applied independently within each regime, resulting in 524 early-regime and 297 late-regime held-out test samples.

\subsubsection{Prediction Before Cycle 600}

Before cycle 600, linear regression provided the best next-50-cycle mean-capacity prediction, with an MAE of 0.3272~Ah and an $R^2$ of 0.8528. Ridge regression achieved the lowest T3 MAE of 0.3270~Ah, although its $R^2$ was only 0.1338. These results indicate that the early-regime mean-capacity trajectory is predominantly smooth and can be represented effectively by a linear model. In contrast, deviations of the future mean capacity from the current-cycle value remain substantially more difficult to predict.

\subsubsection{Prediction After Cycle 600}

After cycle 600, gradient boosting became the best-performing model for both targets. It predicted the next-50-cycle mean capacity with an MAE of 0.3473~Ah and an $R^2$ of 0.7811. For T3, it achieved an MAE of 0.2959~Ah and an $R^2$ of 0.3837. The transition from linear models in the early regime to gradient boosting in the late regime suggests that the later capacity response is less adequately represented by a single linear relationship. This behavior is consistent with the increased influence of test interruptions, restart conditions, and temporary capacity-recovery steps during the later part of the experiment.

Table~\ref{tab:regime_specific_models} summarizes the best-performing model for each target and operating regime. The results show that mean-capacity prediction remains comparatively accurate in both regimes, with $R^2$ values above 0.78. Net-change prediction is less accurate, but its performance improves in the late regime when gradient boosting is used. This improvement suggests that nonlinear interactions between recent capacity history and future capacity change become more important after cycle 600.

\begin{table}[!t]
\centering
\caption{Best Next-50-Cycle Prediction Results by Regime}
\label{tab:regime_specific_models}
\setlength{\tabcolsep}{3.5pt}
\renewcommand{\arraystretch}{1.05}
\begin{tabular}{@{}llrrr@{}}
\toprule
Case & Model & $N_{\rm tr}$ & MAE (Ah) & $R^2$ \\
\midrule
Early, mean   & Linear regression & 2083 & 0.3272 & 0.8528 \\
Early, change & Ridge regression  & 2083 & 0.3270 & 0.1338 \\
Late, mean    & Gradient boosting & 1176 & 0.3473 & 0.7811 \\
Late, change  & Gradient boosting & 1176 & 0.2959 & 0.3837 \\
\bottomrule
\end{tabular}

\smallskip
\begin{minipage}{\columnwidth}
\footnotesize
Early and late refer to cycles before and after cycle 600,
respectively. Mean denotes T1, and change denotes T3.
\end{minipage}
\end{table}

The within-regime results alone do not establish whether a model trained during early operation can generalize to later battery behavior. To evaluate this directly, each early-regime model was refitted using all 2607 available early-regime samples and then evaluated on the same 297 late-regime held-out samples used for the independent late-regime evaluation.

Table~\ref{tab:regime_transfer} compares the performance of models fitted directly to late-regime data with that of models trained only on early-regime data and transferred to the late-regime test set. For mean-capacity prediction, the transferred ridge model increased the MAE from 0.3473 to 0.4094~Ah, corresponding to a 17.9\% increase. Although its $R^2$ remained positive at 0.7542, the reduction in accuracy indicates that the early-regime relationship does not fully represent later operation.

\begin{table}[!t]
\centering
\caption{Transfer of Early-Regime Models to Late-Regime Data}
\label{tab:regime_transfer}
\setlength{\tabcolsep}{3.0pt}
\renewcommand{\arraystretch}{1.05}
\begin{tabular}{@{}lrrrrr@{}}
\toprule
& \multicolumn{2}{c}{Late fit}
& \multicolumn{2}{c}{Early-to-late}
& \shortstack{MAE\\increase} \\
\cmidrule(lr){2-3}
\cmidrule(lr){4-5}
Target
& MAE & $R^2$
& MAE & $R^2$
& (\%) \\
\midrule
Mean capacity & 0.3473 & 0.7811 & 0.4094 &  0.7542 & 17.9 \\
Net change    & 0.2959 & 0.3837 & 0.4109 & -0.1524 & 38.9 \\
\bottomrule
\end{tabular}

\smallskip
\begin{minipage}{\columnwidth}
\footnotesize
MAE values are reported in Ah. Early-to-late denotes models trained
using early-regime data and evaluated using late-regime held-out data.
\end{minipage}
\end{table}

The loss of transferability is more pronounced for the net-change target. The transferred linear model increased the T3 MAE from 0.2959 to 0.4109~Ah, corresponding to a 38.9\% increase, and produced a negative $R^2$ of $-0.1524$. This negative value indicates that the transferred model performed worse than a constant prediction based on the mean late-regime target.

The early-to-late transfer results provide stronger evidence of a changing input--output relationship than the differences between the independently fitted regime-specific models alone. They support the use of regime-aware, adaptive, or periodically updated forecasting models for long-term second-life battery operation. However, the observed transfer failure does not identify its physical cause. Additional variables, including temperature history, rest duration, test-batch interruptions, impedance, and operating conditions, are required to distinguish the effects of irreversible ageing from reversible relaxation and measurement-window effects.

\subsection{Discussion}
The full-period results reveal both a common aging tendency and persistent cell heterogeneity. By cycles 950--1000, captured capacity had declined by 13.1--18.4\% relative to cycles 1--50. Cell~1 showed the lowest late-life capacity and the greatest relative loss, whereas Cell~2 retained the highest captured capacity. In a series string without active balancing, this divergence is operationally important because the first cell to reach a voltage limit constrains the usable charge or discharge of the complete string.

The periodic capacity increases frequently coincide with the start of a new test batch. Several restarts produce synchronized upward steps across all five cells; for example, increases of approximately 0.7--1.2~Ah occur near cycles 621, 967, and 982. Their simultaneous occurrence makes genuine reversal of cell aging unlikely. More plausible contributors are electrochemical relaxation during the interruption, redistribution of lithium concentration gradients, thermal equilibration, and differences in voltage hysteresis or initial state at restart. Because captured capacity is calculated from the time spent traversing the fixed 3.5--4.1~V window, these restart conditions can temporarily extend the measured window without restoring irreversible lost capacity. The increases are therefore retained as physically meaningful operational and measurement effects, while the multi-window trend is used to assess long-term degradation.

The forecasting results separate two levels of predictability. The next-50 mean capacity is comparatively well represented by recent capacity history: ridge and linear regression perform similarly and outperform the tree ensembles over the pooled dataset, indicating that its dominant long-horizon evolution is largely smooth. The slope target is substantially more difficult. Although gradient boosting gives the lowest next-50 slope MAE, its near-zero $R^2$ means that it explains little of the variation among individual future windows. The reduction in slope MAE with increasing horizon mainly reflects temporal averaging and must not be interpreted as improved identification of short-term degradation dynamics. The regime analysis provides a more informative result: nonlinear gradient boosting improves net-change prediction after cycle 600, while an early-trained linear model fails on the same late held-out data. This supports adaptive models that account for test-batch interruptions and changing operating conditions.

These findings should be interpreted within the experiment's scope. The fixed-range captured capacity provides the consistent basis used here to quantify performance drift: a decrease means that less charge is accepted while traversing the same 3.5--4.1~V interval. It remains an operational health indicator rather than a direct full-capacity or state-of-health measurement. Furthermore, the chronological test evaluates later operation of the same five cells; it does not demonstrate transferability to unseen cells, chemistries, or duty cycles. Independent-cell validation and additional predictors such as impedance, incremental-capacity features, temperature history, and operating interruptions are needed before the forecasting model can support general deployment decisions.

\section{Conclusion}

This study experimentally evaluated the long-term performance of five second-life lithium-ion cells reconfigured into a series-connected string for stationary energy-storage applications. The cells were cycled without active balancing, and performance drift was quantified using the charging capacity captured within the fixed 3.5--4.1~V voltage range. The resulting dataset contained 4670 retained cell-cycle observations with common coverage through cycle 1026. Between cycles 1--50 and 950--1000, the captured capacity decreased by 13.1--18.4\% across the five cells. Cell~1 exhibited the largest relative decline, demonstrating how unequal degradation can increase cell-to-cell divergence and cause the weakest cell to progressively limit the usable performance of the complete series string.

The experimental measurements also supported data-driven forecasting of future capacity behavior. Ridge regression predicted the next-50-cycle mean capacity with an MAE of 0.4005~Ah and an $R^2$ of 0.7648, indicating that recent capacity history can provide a useful long-horizon estimate of string performance. In contrast, the future capacity slope was poorly identified because of short-term fluctuations and non-monotonic recovery effects. Replacing the slope target with net capacity change and separating the experiment at cycle 600 revealed a transition from predominantly linear early behavior to a more condition-dependent late response.

Overall, the results contribute to the broader deployment of second-life batteries by showing how cell heterogeneity, operating history, and non-stationary behavior influence both usable performance and predictability after repurposing. Future work will extend the framework to uncertainty-aware and continuously updated models, broader cell populations and chemistries, and application-specific duty cycles to support safer, more reliable, and more economically viable second-life energy-storage systems.

\bibliographystyle{IEEEtran}
\bibliography{references}

@article{harper2019recycling,
  author  = {G. Harper and R. Sommerville and E. Kendrick and L. Driscoll and P. Slater and R. Stolkin and A. Walton and P. Christensen and O. Heidrich and S. Lambert and A. Abbott and K. Ryder and L. Gaines and P. Anderson},
  title   = {Recycling lithium-ion batteries from electric vehicles},
  journal = {Nature},
  volume  = {575},
  number  = {7781},
  pages   = {75--86},
  year    = {2019}
}

@article{zhu2021secondlife,
  author  = {J. Zhu and I. Mathews and D. Ren and W. Li and D. Cogswell and B. Xing and T. Sedlatschek and S. N. R. Kantareddy and M. Yi and T. Gao and Y. Xia and Q. Zhou and T. Wierzbicki and M. Z. Bazant},
  title   = {End-of-life or second-life options for retired electric vehicle batteries},
  journal = {Cell Reports Physical Science},
  volume  = {2},
  number  = {8},
  year    = {2021}
}

@article{stroe2017pfr,
  author  = {D. I. Stroe and V. Knap and M. Swierczynski and A. I. Stroe and R. Teodorescu},
  title   = {Operation of a grid-connected lithium-ion battery energy storage system for primary frequency regulation: A battery lifetime perspective},
  journal = {IEEE Transactions on Industry Applications},
  volume  = {53},
  number  = {1},
  pages   = {430--438},
  year    = {2017}
}

@article{zhao2023bessreview,
  author  = {C. Zhao and P. B. Andersen and C. Traeholt and S. Hashemi},
  title   = {Grid-connected battery energy storage system: A review on application and integration},
  journal = {Renewable and Sustainable Energy Reviews},
  volume  = {182},
  year    = {2023}
}

@article{li2023secondlife,
  author  = {J. Li and S. He and Q. Yang and Z. Wei and Y. Li and H. He},
  title   = {A comprehensive review of second-life batteries toward sustainable mechanisms: Potential, challenges, and future prospects},
  journal = {IEEE Transactions on Transportation Electrification},
  volume  = {9},
  number  = {4},
  pages   = {4824--4845},
  year    = {2023}
}

@inproceedings{zhao2023batteryhealth,
  author    = {C. Zhao and P. B. Andersen and C. Tr{\ae}holt and
               S. Hashemi},
  title     = {Battery health prognosis: Discharging capacity prediction
               at all operating voltage levels},
  booktitle = {Proc. 2023 IEEE Power \& Energy Society General Meeting
               (PESGM)},
  address   = {Orlando, FL, USA},
  pages     = {1--5},
  year      = {2023},
  doi       = {10.1109/PESGM52003.2023.10252691}
}

@article{hu2022secondlife,
  author   = {X. Hu and X. Deng and F. Wang and Z. Deng and
              X. Lin and R. Teodorescu and M. G. Pecht},
  title    = {A review of second-life lithium-ion batteries for
              stationary energy storage applications},
  journal  = {Proceedings of the IEEE},
  volume   = {110},
  number   = {6},
  pages    = {735--753},
  month    = jun,
  year     = {2022},
  doi      = {10.1109/JPROC.2022.3175614}
}

@article{haram2023secondlife,
  author   = {M. H. S. M. Haram and M. T. Sarker and
              G. Ramasamy and E. E. Ngu},
  title    = {Second-life {EV} batteries: Technical evaluation,
              design framework, and case analysis},
  journal  = {IEEE Access},
  volume   = {11},
  pages    = {138799--138812},
  year     = {2023},
  doi      = {10.1109/ACCESS.2023.3340044}
}

@article{martinezlaserna2018technical,
  author   = {E. Martinez-Laserna and E. Sarasketa-Zabala and
              I. Villarreal and D.-I. Stroe and M. Swierczynski and
              A. Warnecke and J.-M. Timmermans and S. Goutam and
              N. Omar and P. Rodriguez},
  title    = {Technical viability of battery second life:
              A study from the ageing perspective},
  journal  = {IEEE Transactions on Industry Applications},
  volume   = {54},
  number   = {3},
  pages    = {2703--2713},
  month    = {May--Jun.},
  year     = {2018},
  doi      = {10.1109/TIA.2018.2801262}
}

@article{braco2020experimental,
  author   = {E. Braco and I. San Mart{\'i}n and A. Berrueta and
              P. Sanchis and A. Urs{\'u}a},
  title    = {Experimental assessment of cycling ageing of lithium-ion
              second-life batteries from electric vehicles},
  journal  = {Journal of Energy Storage},
  volume   = {32},
  pages    = {101695},
  year     = {2020},
  issn     = {2352-152X},
  doi      = {10.1016/j.est.2020.101695}
}

@article{cui2024secondlife,
  author  = {X. Cui and M. A. Khan and G. Pozzato and
             S. Singh and R. Sharma and S. Onori},
  title   = {Taking second-life batteries from exhausted to empowered
             using experiments, data analysis, and health estimation},
  journal = {Cell Reports Physical Science},
  volume  = {5},
  number  = {5},
  pages   = {101941},
  year    = {2024},
  doi     = {10.1016/j.xcrp.2024.101941}
}

@article{jo2022ahthroughput,
  author  = {S. Jo and W. Kim and J. Kim and K.-S. Kim},
  title   = {Study on actual {Ah}-throughput-based health indicator
             of battery module consisting of inconsistent cells for
             its second life},
  journal = {Electronics Letters},
  volume  = {58},
  number  = {15},
  pages   = {588--590},
  year    = {2022},
  doi     = {10.1049/ell2.12523}
}

\end{document}